\documentclass[conference]{IEEEtran}
\IEEEoverridecommandlockouts

\usepackage{cite}
\usepackage{amsmath,amssymb,amsfonts}
\usepackage{graphicx}
\usepackage{textcomp}
\usepackage{url}
\usepackage{xcolor}
\usepackage{bm}
\usepackage{array}
\usepackage{comment}
\usepackage{tabularx}
\usepackage[linesnumbered,ruled,vlined]{algorithm2e}
\begin{document}


\title{Lightweight Inter-Patient ECG Arrhythmia Classification Using Quantum-Inspired Feature Fusion and Imbalance-Aware Learning}

\author{
\IEEEauthorblockN{
Anichur Rahman\IEEEauthorrefmark{1},
Md Ahsan Karim\IEEEauthorrefmark{2},
Mohammad Rakib Hossain\IEEEauthorrefmark{2},\\
Lei Chen\IEEEauthorrefmark{1}, 
Md Shohel Rana\IEEEauthorrefmark{1}
\thanks{Corresponding author: Md Shohel Rana.}
}

\IEEEauthorblockA{
\IEEEauthorrefmark{1}
School of Computing, Georgia Southern University, 
Statesboro, GA 30458, USA\\
\{ar36248, lchen, mrana\}@georgiasouthern.edu
}

\IEEEauthorblockA{
\IEEEauthorrefmark{2}
Department of CSE, National Institute of Textile Engineering and Research (NITER),\\
Constituent Institute of Dhaka University, 
Savar, Dhaka-1350, Bangladesh\\
makarim11@niter.edu.bd, gmrakibhossain43@gmail.com
}
}    

\maketitle

\begin{abstract}

Automated electrocardiogram (ECG) arrhythmia classification on low-resource platforms must cope with highly skewed class distributions, variability across unseen patients, and tight computational budgets. To examine these challenges, this work develops a compact, quantum-inspired framework that joins learned beat morphology with handcrafted temporal and morphological descriptors. A small one-dimensional convolutional network (Tiny-CNN) encodes each 256-sample MLII beat, while a parallel classical branch maps the standardized descriptors to bounded cosine and sine representations. Experiments follow the inter-patient DS1/DS2 protocol of the MIT-BIH Arrhythmia Database and consider four AAMI-oriented classes: N, SVEB, VEB, and F. The 18,484-parameter fusion model raises balanced accuracy from 50.59\% (waveform only) to 56.83\%. It also exceeds direct classical feature fusion in balanced accuracy (55.12\%), although its Macro-F1 is slightly lower (0.5135 versus 0.5193). Five imbalance-aware training strategies are then compared, with focal loss and tempered sampling selected according to validation Macro-F1. Under static QDQ S8S8 quantization, the selected model reaches 93.39\% accuracy, 0.5504 Macro-F1, and 0.9305 Weighted-F1, with a 61.25~KB ONNX file and a mean single-beat CPU latency of 0.080~ms. Quantization does not shrink the serialized model, and its effect on class-wise performance depends on the training objective. In a supplementary federated averaging experiment involving six record-disjoint, non-IID clients, the model attains 91.10\% accuracy and 0.5053 Macro-F1 while raw training data remain local. The findings indicate that lightweight and decentralized ECG classification is feasible, but reliable recognition of minority classes remains unresolved.
\end{abstract}


\section{Introduction}

Electrocardiogram (ECG) arrhythmia classification in resource-constrained edge settings faces three interconnected challenges. First, patient-independent evaluation using record-disjoint protocols such as DS1/DS2~\cite{dechazal2004heartbeat} is essential for assessing generalization, whereas intra-patient protocols may overestimate performance. Recent studies address inter-patient evaluation and temporal context~\cite{lim2024adaptiveecg,feng2026pathfusion}. Second, severe class imbalance in ECG datasets can bias predictions toward majority classes~\cite{zubair2022costsensitive}, motivating imbalance-aware objectives such as focal loss~\cite{lin2017focal,romdhane2020ecg}. Third, decentralized healthcare analytics requires learning from distributed data without centralizing sensitive patient information~\cite{rieke2020fedhealth,ying2023fedecg,rahman2026fedhetero}.


Existing studies have largely addressed these challenges separately, leaving their combined evaluation within a lightweight inter-patient ECG classification framework comparatively underexplored. This paper integrates quantum-inspired angular feature encoding, compact architecture design, imbalance-aware optimization, static quantization, and federated training feasibility. The main contributions are:

\begin{enumerate}
    \item \textbf{Quantum-inspired lightweight feature fusion:}
    An 18{,}484-parameter Tiny-CNN architecture that combines waveform representations with a bounded 20-dimensional angular encoding of handcrafted temporal--morphological features, improving balanced accuracy over the waveform-only baseline.

    \item \textbf{Imbalance-aware optimization and quantization robustness:}
    A comparative evaluation of five training configurations and static 8-bit quantization variants. Focal loss with natural sampling achieves the highest observed FP32 test Macro-F1 of 0.5541, while QDQ S8S8 quantization yields 94.39\% accuracy and 0.5547 Macro-F1 with sub-millisecond CPU inference.

    \item \textbf{Federated training feasibility:}
    An evaluation of the proposed architecture under FedAvg~\cite{mcmahan2017fedavg} across six record-disjoint non-IID clients, achieving 91.10\% accuracy without centralizing raw ECG training samples.
\end{enumerate}

\textbf{Organization:} The rest of this paper is organized as follows. Section~II reviews related work, Section~III describes the methodology, Section~IV presents the results and limitations, and Section~V concludes the paper.

\section{Related Work}

\subsection{Inter-Patient ECG Classification and Class Imbalance}

The inter-patient DS1/DS2 protocol introduced by de~Chazal et al.~\cite{dechazal2004heartbeat} provides a standard benchmark for assessing ECG classification generalization while limiting patient-specific data leakage. Romdhane et al.~\cite{romdhane2020ecg} employed a CNN with focal loss to address heartbeat class imbalance, while Li et al.~\cite{li2022interpatient} and Wu et al.~\cite{wu2022ensemble} investigated residual and ensemble CNN architectures with imbalance-aware optimization. Attention-based approaches further improved representation learning through spatial, channel, and dual attention mechanisms~\cite{xu2022interpatient,lyu2023dualattention}. Zubair and Yoon~\cite{zubair2022costsensitive} explored dynamic class reweighting to improve minority-class sensitivity without data augmentation. Transformer-based architectures have also been investigated for temporal dependency modeling and compact ECG classification~\cite{hu2022transformer,meng2022transformer}. Hybrid approaches combining complementary representations have demonstrated potential for inter-patient classification~\cite{di2024intra}.

\subsection{Lightweight and Quantum-Inspired ECG Learning}

Resource-constrained ECG inference requires careful consideration of model complexity, memory footprint, and computational efficiency. Farag~\cite{farag2023tinycnn} proposed a matched filter-based CNN for inter-patient ECG classification, reporting a 15~KB model footprint and sub-millisecond inference latency. Abadade et al.~\cite{abadade2023tinyml} reviewed TinyML optimization techniques, including quantization, pruning, and knowledge distillation. Handcrafted temporal--morphological features also provide compact representations for single-lead ECG classification~\cite{lee2021explainable}.

Quantum machine learning (QML) has been investigated across biomedical applications~\cite{maheshwari2022qmlbiomedical,ullah2024qmlhealthcare}. However, a recent systematic review found insufficient consistent empirical evidence of quantum utility in digital health~\cite{gupta2025qmlhealth}. Accordingly, the proposed angular encoding is a classical, quantum-inspired feature transformation that requires neither quantum hardware nor quantum circuit execution and does not claim quantum advantage.

\subsection{Federated Learning for ECG Classification}

Federated learning enables collaborative model training without centralizing raw patient data~\cite{mcmahan2017fedavg,rieke2020fedhealth}. Weimann and Conrad~\cite{weimann2024federated} investigated federated deep residual networks for ECG classification, while ECG-specific federated frameworks have addressed limited labeled data and heterogeneous client distributions~\cite{ying2023fedecg,rahman2026fedhetero}. Nevertheless, federated learning alone does not guarantee formal privacy.

Although these research directions address complementary challenges, their combined evaluation within a compact inter-patient ECG classification framework remains comparatively underexplored. This study integrates quantum-inspired feature fusion, imbalance-aware optimization, static quantization, and federated training feasibility within a unified experimental framework.

\begin{table}[!t]
\centering
\caption{MIT-BIH inter-patient split and class distribution.}
\label{tab:mitbih_split_distribution}
\begin{tabular}{lrrrrrr}
\hline
\textbf{Split} & \textbf{Records} & \textbf{N} & \textbf{SVEB} & \textbf{VEB} & \textbf{F} & \textbf{Total Beats} \\
\hline
Train & 18 & 37,875 & 825 & 3,154 & 380 & 42,234 \\
Validation & 4 & 7,971 & 119 & 634 & 34 & 8,758 \\
Test & 22 & 44,241 & 1,837 & 3,220 & 388 & 49,686 \\
\hline
\end{tabular}
\begin{flushleft}
\footnotesize
Records are mutually disjoint across splits. The held-out test set follows the DS2 inter-patient protocol, with paced records excluded.
\end{flushleft}
\end{table}








\begin{table*}[!t]
\centering
\caption{Initial model ablation comparing waveform-only, classical fusion, and quantum-inspired fusion architectures.}
\label{tab:model_ablation}
\resizebox{\linewidth}{!}{%
\begin{tabular}{llllrrrr}
\hline
\textbf{Model} & \textbf{Waveform} & \textbf{Auxiliary Features} & \textbf{Params} & \textbf{Accuracy} & \textbf{Balanced Acc.} & \textbf{Macro-F1} & \textbf{Weighted-F1} \\
\hline
M1 & Tiny-CNN & None & 15,412 & 0.8677 & 0.5059 & 0.4639 & 0.8783 \\
M2 & Tiny-CNN & Classical (10-d) & 18,164 & 0.8401 & 0.5512 & 0.5193 & 0.8743 \\
M3 & Tiny-CNN & Quantum-inspired (20-d) & 18,484 & 0.8552 & 0.5683 & 0.5135 & 0.8807 \\
\hline
\end{tabular}%
}
\end{table*}

\begin{figure*}[!t]
    \centering
    \includegraphics[width=\textwidth]{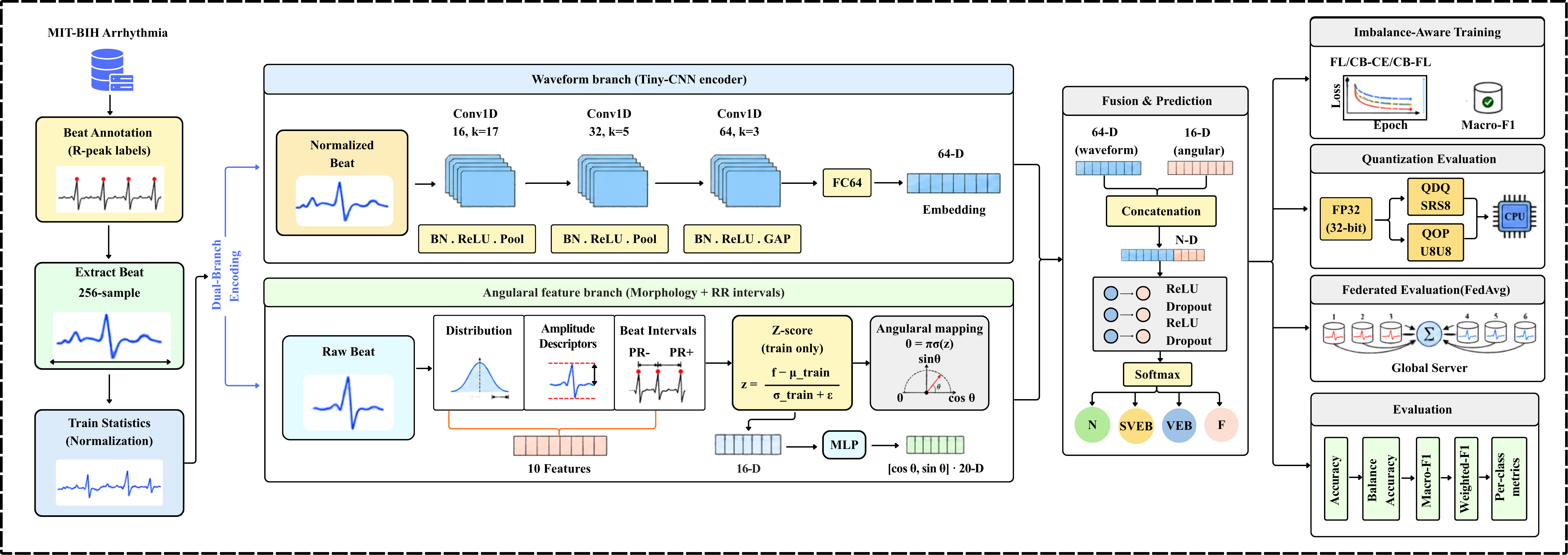}
    \caption{Overall framework of the proposed quantum-inspired lightweight ECG arrhythmia detection system.}
    \label{fig:overall_framework}
\end{figure*}

\begin{table*}[!t]
\centering
\caption{Imbalance-aware retraining results for the proposed M3 quantum-inspired fusion model.}
\label{tab:imbalance_aware_results}
\resizebox{\linewidth}{!}{
\begin{tabular}{lllrccc}
\hline
\textbf{Model} & \textbf{Loss} & \textbf{Sampling} & \textbf{Accuracy} & \textbf{Balanced Acc.} & \textbf{Macro-F1} & \textbf{Weighted-F1} \\
\hline
PREV-M3 & Cross-Entropy & Weighted Sampler & 0.8552 & 0.5683 & 0.5135 & 0.8807 \\
\textbf{S6A} & Focal Loss & Natural & \textbf{0.9383} & 0.5406 & \textbf{0.5541} & \textbf{0.9335} \\
\textbf{S6B} & Class-Balanced CE & Natural & 0.8649 & \textbf{0.5753} & 0.5446 & 0.8935 \\
S6C & Class-Balanced Focal & Natural & 0.9083 & 0.5472 & 0.5234 & 0.9098 \\
\textbf{S6D} & Focal Loss & Tempered Sampler & 0.8894 & 0.5534 & 0.5333 & 0.9029 \\
S6E & Class-Balanced Focal & Tempered Sampler & 0.8717 & 0.5538 & 0.4991 & 0.8865 \\
\hline
\end{tabular}%
}
\end{table*}

\section{Methodology}
\label{sec:methodology}

\subsection{Study Overview}

Figure~\ref{fig:overall_framework} illustrates the proposed
framework, which combines Tiny-CNN waveform encoding
with quantum-inspired angular feature fusion,
imbalance-aware optimization, static quantization,
and federated training.

\subsection{MIT-BIH Dataset and Inter-Patient Protocol}

The MIT-BIH Arrhythmia Database contains 48 two-channel
ECG recordings from 47 subjects~\cite{goldberger2000physiobank}.
Following the DS1/DS2 protocol~\cite{dechazal2004heartbeat},
four paced recordings (102, 104, 107, and 217) were
excluded. DS1 was partitioned into 18 training and four
validation records using rare-class-preserving selection,
while DS2 retained 22 held-out test records.
Table~\ref{tab:mitbih_split_distribution} summarizes
the class distributions. The normal class constitutes
89.68\% of training beats.

\begin{table*}[!t]
\centering
\caption{Final quantization and edge-oriented deployment results.}
\label{tab:quantization_deployment}
\resizebox{\linewidth}{!}{
\begin{tabular}{llrrrrrr}
\hline
\textbf{Model} & \textbf{Variant} & \textbf{Size (KB)} & \textbf{CPU Latency (ms)} & \textbf{Accuracy} & \textbf{Balanced Acc.} & \textbf{Macro-F1} & \textbf{Weighted-F1} \\
\hline
S6A M3 Focal Natural & FP32 & 38.139 & 0.0674 & 0.9383 & 0.5405 & 0.5541 & 0.9334 \\
\textbf{S6A M3 Focal Natural} & \textbf{QDQ S8S8} & \textbf{61.254} & \textbf{0.0908} & \textbf{0.9439} & \textbf{0.5414} & \textbf{0.5547} & \textbf{0.9365} \\
S6A M3 Focal Natural & QOperator U8U8 & 40.551 & 0.0908 & 0.9404 & 0.5399 & 0.5541 & 0.9345 \\
\hline
S6B M3 CBCE Natural & FP32 & 38.131 & 0.0907 & 0.8649 & 0.5753 & 0.5446 & 0.8935 \\
S6B M3 CBCE Natural & QDQ S8S8 & 61.245 & 0.0807 & 0.9243 & 0.4395 & 0.4911 & 0.9103 \\
S6B M3 CBCE Natural & QOperator U8U8 & 40.553 & 0.1262 & 0.8614 & 0.5735 & 0.5375 & 0.8908 \\
\hline
S6D M3 Focal Tempered & FP32 & 38.203 & 0.1441 & 0.8894 & 0.5537 & 0.5335 & 0.9029 \\
S6D M3 Focal Tempered & QDQ S8S8 & 61.245 & 0.0795 & 0.9339 & 0.5524 & 0.5504 & 0.9305 \\
S6D M3 Focal Tempered & QOperator U8U8 & 40.556 & 0.0833 & 0.8900 & 0.5522 & 0.5333 & 0.9031 \\
\hline
\end{tabular}%
}

\end{table*}

\subsection{Beat Extraction and Classical Features}

The MLII lead was identified by lead name, and each
annotated beat was extracted as a 256-sample window:
\begin{equation}
\mathbf{x}_i =
[s_{r_i-128},\ldots,s_{r_i+127}]^\top
\in\mathbb{R}^{256},
\label{eq:beat_extraction}
\end{equation}
where $r_i$ denotes the annotated beat location.
Beats were mapped into four AAMI-oriented classes:
normal and bundle-branch-related (N), supraventricular
ectopic (SVEB), ventricular ectopic (VEB), and fusion (F).
The scarce Q class was excluded.

Each beat was additionally represented by a
10-dimensional handcrafted feature vector:
\begin{equation}
\begin{aligned}
\mathbf{f}_i = [&\mu_i,\sigma_i,\mathrm{RMS}_i,
x_i^{\min},x_i^{\max},\\
&\mathrm{PTP}_i,E_i,A_i,
RR_i^{-},RR_i^{+}]^\top,
\end{aligned}
\label{eq:classical_features}
\end{equation}
The descriptors comprise mean, standard deviation,
RMS amplitude, minimum, maximum, peak-to-peak
amplitude, mean squared energy, mean absolute area,
and previous and subsequent RR intervals. Missing RR intervals were imputed
using training-set medians. Waveforms and handcrafted
features were standardized using training-only
statistics, which were applied unchanged to validation
and test samples.

\begin{table}[!t]
\centering
\caption{Federated feasibility of the M3 QI-fusion model.}
\label{tab:federated_feasibility}

\footnotesize
\setlength{\tabcolsep}{4pt}
\renewcommand{\arraystretch}{1.25}

\begin{tabularx}{\columnwidth}{
@{}l
>{\centering\arraybackslash}X
>{\centering\arraybackslash}X@{}
}
\hline

\textbf{Metric} &
\textbf{Centralized M3 QI-Fusion} &
\textbf{Federated M3 QI-Fusion (FedAvg)} \\

\hline
Clients   & 1      & 6 \\
Acc.      & 0.8552 & 0.9110 \\
Bal. Acc. & 0.5683 & 0.5448 \\
Macro-F1  & 0.5135 & 0.5053 \\
W-F1      & 0.8807 & 0.9113 \\
\hline

\end{tabularx}
\end{table}

\subsection{Quantum-Inspired Angular Feature Encoding}
\label{subsec:qi_encoding}

To form the proposed quantum-inspired auxiliary representation, 
the standardized feature vector $\mathbf{z}_i\in\mathbb{R}^{10}$ 
was mapped into a bounded angular domain and encoded using 
paired trigonometric components:
\begin{equation}
\begin{aligned}
\theta_{i,j} &= \pi\sigma(z_{i,j}),\\
\mathbf{q}_i &=
[\cos\boldsymbol{\theta}_i\,\|\,
\sin\boldsymbol{\theta}_i]^\top
\in \mathbb{R}^{20},
\end{aligned}
\label{eq:angular_encoding}
\end{equation}
where $\sigma(\cdot)$ denotes the logistic sigmoid function, 
$\boldsymbol{\theta}_i=[\theta_{i,1},\ldots,\theta_{i,10}]$, 
and $\|$ denotes concatenation. The mapping is termed 
\emph{quantum-inspired} because it adopts an angle-based 
state-like representation without requiring quantum hardware 
or circuit execution, yielding a bounded embedding suitable 
for lightweight neural fusion.

\subsection{Lightweight Tiny-CNN Fusion Architecture}
\label{subsec:model_architecture}

Three model families were evaluated: M1 used only the ECG 
waveform branch, M2 fused the waveform encoder with the 
standardized 10-dimensional classical feature vector, and 
the proposed M3 fused the same encoder with the 
20-dimensional quantum-inspired representation $\mathbf{q}_i$.

The waveform branch employs a compact 1D convolutional 
encoder with three stages:
\begin{itemize}
    \item Conv1D$(1\!\rightarrow\!16,\,k=7)$ + BatchNorm + ReLU + MaxPool,
    \item Conv1D$(16\!\rightarrow\!32,\,k=5)$ + BatchNorm + ReLU + MaxPool,
    \item Conv1D$(32\!\rightarrow\!64,\,k=3)$ + BatchNorm + ReLU + Adaptive Global Average Pooling.
\end{itemize}
The pooled representation is projected into a 64-dimensional 
signal embedding. For M3, a two-layer multilayer perceptron 
transforms $\mathbf{q}_i$ into a 16-dimensional auxiliary 
embedding. The encoding, fusion, and prediction operations 
are jointly expressed as
\begin{equation}
\begin{aligned}
\mathbf{h}_i^{(s)} &= \Phi_{\mathrm{CNN}}(\hat{\mathbf{x}}_i),\\
\mathbf{h}_i^{(q)} &= \Phi_q(\mathbf{q}_i),\\
\hat{\mathbf{p}}_i &=
\operatorname{softmax}\left(
\Phi_c([\mathbf{h}_i^{(s)}\,\|\,
\mathbf{h}_i^{(q)}])
\right).
\end{aligned}
\label{eq:fusion_prediction}
\end{equation}
Here, $\Phi_{\mathrm{CNN}}$, $\Phi_q$, and $\Phi_c$ denote 
the waveform encoder, auxiliary encoder, and classification 
head, respectively, while $\|$ denotes concatenation. 
The output represents class probabilities over 
$\{\mathrm{N},\mathrm{SVEB},\mathrm{VEB},\mathrm{F}\}$.

\subsection{Training Objectives and Imbalance-Aware Optimization}
\label{subsec:training_imbalance}

The initial central comparison among M1, M2, and M3 used weighted resampling to increase minority-class exposure during mini-batch optimization. Models were selected using validation Macro-F1, which assigns equal importance to each heartbeat class under severe imbalance.

Because the training distribution remained highly long-tailed, the proposed M3 model was further retrained under imbalance-aware objectives. Five configurations were analyzed:
\begin{enumerate}
    \item Focal loss with natural sampling,
    \item Class-balanced cross-entropy with natural sampling,
    \item Class-balanced focal loss with natural sampling,
    \item Focal loss with tempered weighted sampling,
    \item Class-balanced focal loss with tempered weighted sampling.
\end{enumerate}

The multiclass focal objective was implemented as
\begin{equation}
\mathcal{L}_{\mathrm{focal}}
=
-\frac{1}{N}
\sum_{i=1}^{N}
\alpha_{y_i}
(1-p_{i,y_i})^\gamma
\log(p_{i,y_i}),
\label{eq:focal_loss}
\end{equation}
where $p_{i,y_i}$ is the predicted probability of the true class, $\gamma=2$ controls the emphasis on hard samples, and $\alpha_{y_i}$ is optionally supplied by class-balanced weights \cite{lin2017focal}.

For class-balanced weighting, the effective-number formulation was used:
\begin{equation}
w_c =
\frac{1-\beta}{1-\beta^{n_c}},
\label{eq:cb_weight}
\end{equation}
where $n_c$ is the training count of class $c$ and $\beta=0.9999$ controls the degree of class reweighting \cite{cui2019classbalanced}. The weights were normalized before being applied to cross-entropy or focal loss.

All Step~6 models retained the same M3 architecture so that performance differences reflected optimization strategy rather than architectural expansion. Model checkpoints were selected exclusively by validation Macro-F1, and DS2 test evaluation was performed only after training completion.

\begin{figure}[!t]
\centering
\includegraphics[width=0.95\columnwidth]{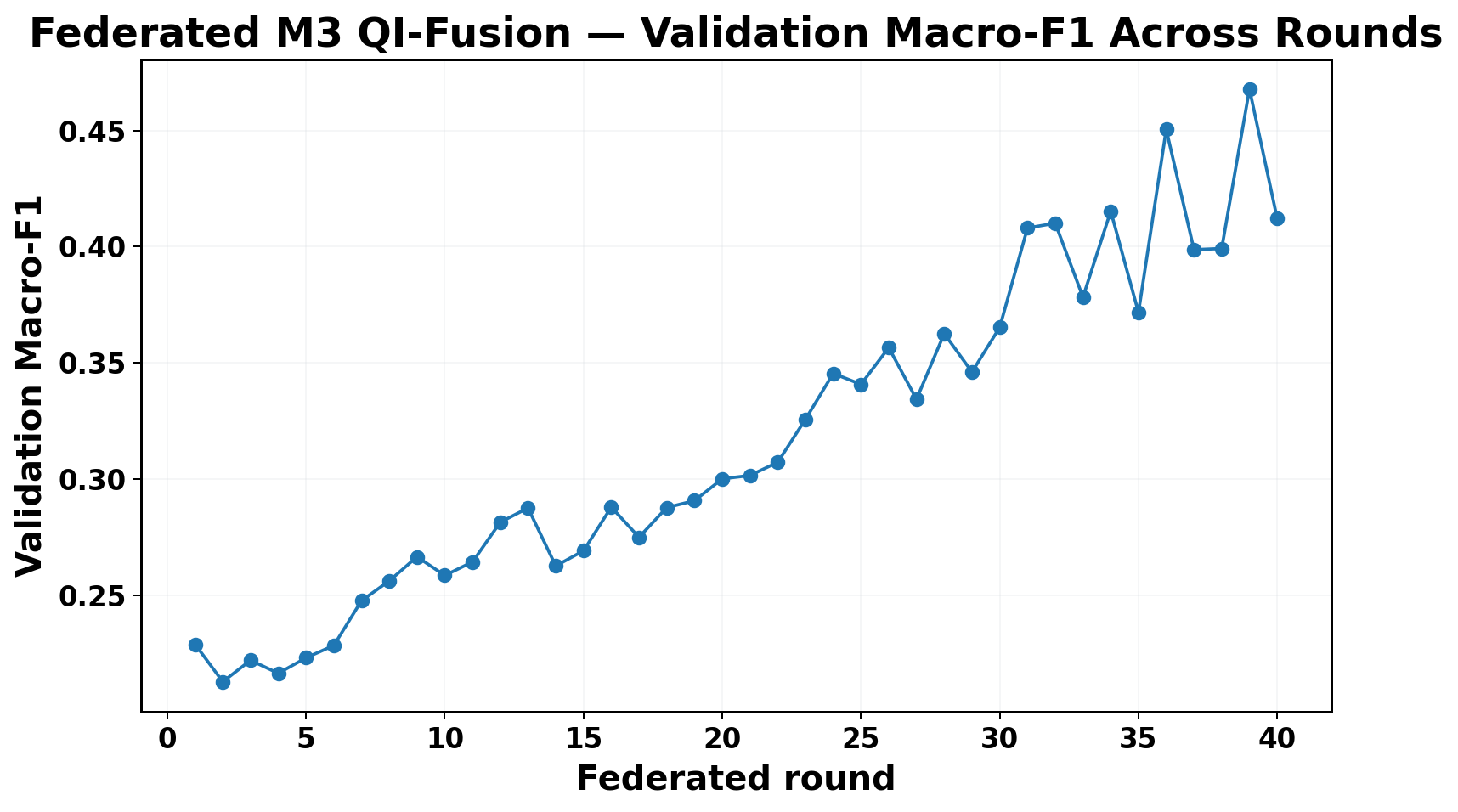}
\caption{Validation Macro-F1 progression across federated communication rounds for the proposed M3 quantum-inspired fusion model under the FedAvg optimization strategy. The curve illustrates convergence behavior under decentralized record-disjoint client training with heterogeneous non-IID ECG distributions.}
\label{fig:federated_val_macro_f1}
\end{figure}

\subsection{Static 8-Bit Quantization and Edge-Oriented Evaluation}
\label{subsec:quantization}

Selected imbalance-aware M3 configurations were exported from PyTorch to ONNX and evaluated using static 8-bit post-training quantization~\cite{onnxruntime_quantization,pytorch_onnx_export}. Numerical verification before quantization showed maximum logit discrepancies on the order of $10^{-6}$ between PyTorch and ONNX outputs.

Two quantization formats were evaluated: QDQ S8S8, using signed 8-bit activations and weights, and QOperator U8U8, using unsigned 8-bit activations and weights. Quantization parameters were estimated using 1{,}024 calibration samples drawn exclusively from the training partition, with at least 64 beats per class when available.

Deployment-oriented evaluation considered classification performance, serialized ONNX file size, and mean CPU batch-1 inference latency, measured over 1{,}000 timed runs following 100 warm-up inferences.

\subsection{Federated Training Feasibility}
\label{subsec:federated_learning}

A complementary experiment evaluated the feasibility of decentralized M3 training using Federated Averaging (FedAvg)~\cite{mcmahan2017fedavg}. The 18 DS1 training records were distributed across six simulated record-disjoint clients, inducing heterogeneous non-IID class distributions. At each communication round $t$, clients received the global model, performed one local optimization epoch, and returned updated parameters. The server aggregated these updates through sample-weighted averaging:
\begin{equation}
\mathbf{w}^{(t+1)}
=
\sum_{k=1}^{K}
\frac{n_k}{\sum_{j=1}^{K} n_j}
\mathbf{w}_{k}^{(t+1)},
\label{eq:fedavg}
\end{equation}
where $K=6$ and $n_k$ denotes the number of training beats at client $k$. The global model was monitored using the fixed validation set and evaluated on the held-out DS2 test set. Communication overhead was estimated as $C_{\mathrm{total}}=2KR|\mathbf{w}|$, where $R$ is the number of communication rounds and $|\mathbf{w}|$ denotes the serialized model-state size.

\subsection{Evaluation Metrics}

Performance was assessed using accuracy, balanced
accuracy, Macro-F1, and Weighted-F1. Validation
Macro-F1 served as the model-selection criterion.

\section{Results and Discussion}

\subsection{Baseline and Feature-Fusion Ablation}

Table~\ref{tab:model_ablation} compares the three architectural variants under weighted resampling. The waveform-only M1 achieves 86.77\% accuracy, 0.5059 Balanced Accuracy, and 0.4639 Macro-F1. Incorporating classical handcrafted features (M2) improves Balanced Accuracy and Macro-F1 to 0.5512 and 0.5193, respectively, despite reducing overall accuracy to 84.01\%.

The proposed quantum-inspired M3 achieves the highest Balanced Accuracy (0.5683) and Weighted-F1 (0.8807), with 85.52\% accuracy and 0.5135 Macro-F1. Although its Macro-F1 is slightly lower than M2, the improved Balanced Accuracy indicates better mean class-wise recall. M3 contains 18{,}484 parameters, compared with 15{,}412 for M1 and 18{,}164 for M2, introducing only 320 additional parameters relative to classical feature fusion.

These results suggest that bounded angular encoding provides a complementary representation for class-balanced learning, although its benefits are metric-dependent. The transformation is entirely classical and does not imply quantum computational advantage.

\subsection{Imbalance-Aware Optimization}

Table~\ref{tab:imbalance_aware_results} compares five imbalance-aware training configurations. S6A (focal loss with natural sampling) achieves the highest observed DS2 accuracy (93.83\%), Macro-F1 (0.5541), and Weighted-F1 (0.9335). Its focal modulation term reduces the contribution of easily classified samples, allowing greater emphasis on difficult examples.

S6B (class-balanced cross-entropy) achieves the highest Balanced Accuracy (0.5753), but lower accuracy (86.49\%) and Macro-F1 (0.5446), illustrating the trade-off introduced by effective-number-based class weighting~\cite{cui2019classbalanced}. S6C and S6D achieve intermediate Macro-F1 scores of 0.5234 and 0.5333, respectively, whereas S6E obtains the lowest Macro-F1 (0.4991) among the retraining configurations.

Relative to the initial M3 baseline, S6A improves Macro-F1 from 0.5135 to 0.5541 and accuracy from 85.52\% to 93.83\%. S6D remains the validation-selected configuration, while S6A represents the strongest observed DS2 configuration. Both are included in the subsequent quantization analysis, alongside S6B.

\subsection{Quantized Deployment Results}

Table~\ref{tab:quantization_deployment} summarizes the FP32 and static 8-bit ONNX results. QDQ S8S8 quantization of S6A achieves the highest observed test accuracy (94.39\%), Macro-F1 (0.5547), and Weighted-F1 (0.9365), compared with 93.83\%, 0.5541, and 0.9334 in FP32, respectively. However, the serialized model size increases from 38.14~KB to 61.25~KB, while mean CPU batch-1 latency increases from 0.0674~ms to 0.0908~ms. Quantization therefore preserves classification performance but does not provide compression or acceleration for this configuration.

The QOperator U8U8 variant achieves 94.04\% accuracy and 0.5541 Macro-F1 with a smaller footprint of 40.55~KB than QDQ S8S8 and identical measured latency.

Quantization sensitivity varies across training objectives. For S6B, QDQ S8S8 increases accuracy from 86.49\% to 92.43\%, but reduces Balanced Accuracy from 0.5753 to 0.4395 and Macro-F1 from 0.5446 to 0.4911. Conversely, S6D improves from 88.94\% to 93.39\% accuracy and from 0.5335 to 0.5504 Macro-F1 after QDQ quantization.

These findings highlight the importance of evaluating class-balanced metrics alongside accuracy when quantizing imbalanced classifiers. S6A QDQ S8S8 provides the strongest observed classification performance among the evaluated deployment variants, while retaining sub-millisecond CPU inference. Nevertheless, the results establish quantization robustness rather than hardware-level deployment efficiency.

\subsection{Federated Training Feasibility}

Table~\ref{tab:federated_feasibility} compares centralized and federated M3 training. Under FedAvg~\cite{mcmahan2017fedavg}, the federated model achieves 91.10\% DS2 accuracy and 0.9113 Weighted-F1, compared with 85.52\% and 0.8807 for centralized M3. However, Macro-F1 decreases from 0.5135 to 0.5053, and Balanced Accuracy decreases from 0.5683 to 0.5448. The six record-disjoint clients exhibit substantial
class heterogeneity, with sample counts ranging from
2{,}951 to 8{,}810. Client~0 contains 372 fusion beats
but only two SVEBs, whereas Client~1 contains no
fusion beats. Figure~\ref{fig:federated_val_macro_f1} illustrates the improvement and subsequent stabilization of validation Macro-F1 across communication rounds.

The estimated total communication overhead is approximately 34.27~MB. These results demonstrate the feasibility of decentralized training under record-disjoint non-IID partitions without exchanging raw ECG samples, although the reduced class-balanced performance indicates persistent challenges associated with client heterogeneity.

\subsection{Class-Level Trade-offs and Limitations}

The results reveal a trade-off between overall accuracy and minority-class recognition. Although S6A achieves the highest observed accuracy and Macro-F1 among the FP32 retraining configurations, S6B provides higher mean class-wise recall. In the S6A QDQ S8S8 configuration, normal and ventricular ectopic beats are more reliably recognized, whereas SVEB and fusion beats remain challenging due to class scarcity and morphological overlap. Additional temporal context may improve their discrimination.

Several limitations remain. Evaluation is restricted to single-lead MIT-BIH recordings and annotation-centered beat extraction, limiting conclusions regarding external generalization and end-to-end arrhythmia detection. Although RR intervals provide local temporal information, longer sequence dependencies are not explicitly modeled. The federated experiment uses simulated clients without differential privacy guarantees, while deployment measurements are restricted to CPU-based ONNX inference. Further external, multi-site, and physical edge-hardware validation is required to establish practical deployment feasibility.

\section{Conclusion}

This study presented a lightweight quantum-inspired ECG arrhythmia classification framework integrating angular feature fusion, imbalance-aware optimization, static 8-bit quantization, and federated learning under the MIT-BIH inter-patient DS1/DS2 protocol. The proposed 18{,}484-parameter M3 architecture achieved 56.83\% Balanced Accuracy, outperforming the waveform-only and classical feature-fusion baselines on this metric. Focal loss with natural sampling (S6A) achieved the highest observed FP32 test Macro-F1 of 0.5541 and accuracy of 93.83\%. QDQ S8S8 quantization yielded 94.39\% accuracy, 0.5547 Macro-F1, and 0.9365 Weighted-F1, with a 61.25~KB ONNX footprint and 0.091~ms CPU inference latency, despite increasing model size and latency relative to FP32. Federated training across six record-disjoint non-IID clients achieved 91.10\% accuracy. These findings support lightweight, quantization-robust ECG classification and decentralized training feasibility. Future work will focus on multicenter validation, physical edge-hardware evaluation, differential privacy, extended temporal modeling, and comparative analysis of angular feature representations.

\bibliographystyle{IEEEtran}
\bibliography{sample}

\end{document}